\documentclass[prd,twocolumn,reprint,preprintnumbers,nofootinbib,superscriptaddress,longbibliography]{revtex4-1}

\usepackage{xcolor}
\usepackage{graphicx}
\graphicspath{{./fig/}}
\usepackage{amsmath,amssymb,amsfonts,mathrsfs,bm}
\usepackage[%
colorlinks=true,
linkcolor=blue,
citecolor=blue,
]{hyperref}

\newcommand{\LCDM}{$\Lambda\text{CDM}$}

\newcommand{\eqcontrimark}{\star}
\newcommand{\eqcontri}{$^{\color{blue}\eqcontrimark}$}

\begin{document}

\title{Cosmological Implications of the LUX-ZEPLIN Event for Boosted Dark Matter}

\author{Rouzbeh Rouzbehi\eqcontri}
\email{rrouzbehi@chungbuk.ac.kr}
\affiliation{Department of Physics, Chungbuk National University, Cheongju, Chungbuk 28644, Republic of Korea}

\author{Min Sub Lee\eqcontri}
\email{eminsub@chungbuk.ac.kr}
\affiliation{Department of Physics, Chungbuk National University, Cheongju, Chungbuk 28644, Republic of Korea}

\author{Jeong Han Kim}
\email{jeonghan.kim@cbu.ac.kr}
\affiliation{Department of Physics, Chungbuk National University, Cheongju, Chungbuk 28644, Republic of Korea}

\author{Kyoungchul Kong}
\email{kckong@ku.edu}
\affiliation{Department of Physics and Astronomy, University of Kansas, Lawrence, KS 66045, USA}

\author{Jong-Chul Park}
\email{jcpark@cnu.ac.kr}
\affiliation{Department of Physics and Institute for Sciences of the Universe, Chungnam National University, Daejeon 34134, Republic of Korea}

\def\thefootnote{$\eqcontrimark$}
\footnotetext{These authors contributed equally to this work.}
\def\thefootnote{\arabic{footnote}}
\setcounter{footnote}{0}

\begin{abstract}
The recent observation of a nuclear recoil event at $248\pm23_{\rm stat}\pm23_{\rm sys}\,\mathrm{keV}$ by the LUX-ZEPLIN (LZ) experiment, with a global background-only significance of $2.6\sigma$, has motivated renewed interest in alternative dark matter (DM) interpretations. 
We investigate a two-component boosted DM (BDM) interpretation of this high-energy recoil and study the cosmological evolution of LZ-motivated parameter sets satisfying the relic abundance requirements of the two-component system. 
We consider the conversion process $\chi_2\bar{\chi}_2\rightarrow\chi_1\bar{\chi}_1$, which produces relativistic particles of the lighter component capable of scattering off xenon nuclei. 
In our previous work, we showed that energy transfer between the two components can suppress small-scale structures and produce a 21-cm signal distinguishable from that of $\Lambda$CDM. 
Here, we examine whether this signature persists for parameter choices that could accommodate the LZ recoil. 
We focus on the scalar--pseudoscalar interaction, which gives the smallest ratio of low- to high-energy xenon recoils among the cases studied. 
We find that the LZ-motivated parameter space produces the suppression of the linear matter power spectrum on small scales, which can delay the formation of the first galaxies, shifting features in the cosmic dawn 21-cm power spectrum to lower redshifts. Only in part of the parameter space, this shift may be distinguishable from $\Lambda$CDM.
These results highlight the complementarity of direct detection and 21-cm cosmology in probing the scattering interactions and cosmological evolution of the BDM model.
\end{abstract}

\maketitle

%--------------------------------------------------
\section{Introduction}
\label{sec:intro}
%-------------------------------------------------

A wealth of astrophysical and cosmological observations, including galaxy rotation curves, galaxy-cluster dynamics, gravitational lensing, and the cosmic microwave background (CMB), provides compelling evidence for the existence of dark matter (DM)~\cite{1980ApJ...238..471R,Corbelli:1999af,Refregier:2003ct,Allen:2011zs,Rubakov:2019lyf}. 
Despite this evidence, the nature of DM remains unknown, and its mass, non-gravitational interactions, and possible internal structure are still open questions. 
A broad experimental and observational program has therefore been developed to investigate DM through complementary approaches~\cite{Kim:2020coy,Fang:2024ple,Dong:2025mdk,Moroi:2026ges,Kim:2026mto,Alcaraz:2026rdl,Kim:2026qxd}. 
Direct detection experiments search for energy deposited by DM scattering in terrestrial targets, while indirect searches and collider experiments probe its annihilation, decay, and possible connections to the Standard Model (SM). 
Cosmological observations provide a complementary perspective by constraining how DM affects the expansion history of the Universe and the growth of structure over a wide range of scales. 
Combining conventional particle physics searches with cosmological observations is particularly important for models in which the dark sector contains multiple particle species whose interactions can alter the evolution of DM.

The LUX-ZEPLIN (LZ) experiment has recently extended its nuclear-recoil analysis to energies approaching $270\,\mathrm{keV}$ and reported a candidate event at
\[
E_R=248\pm23_{\rm stat}\pm23_{\rm sys}\,\mathrm{keV}
\]
in an exposure of $2.84$ tonne years~\cite{LZ2026Extended}. 
The event has a global background-only significance of $2.6\sigma$, with a maximum local significance of $3.4\sigma$ among the models tested. 
Although this observation does not establish a DM signal, its unusually high recoil energy has motivated considerable interest in possible new physics interpretations. 
In conventional elastic scattering, Galactic halo DM is expected to be non-relativistic, with characteristic velocities $\upsilon\sim10^{-3}c$. 
The available kinetic energy therefore limits the recoil energy that can be transferred to a target nucleus. 
Accommodating a recoil near $248\,\mathrm{keV}$ within this paradigm generally requires a sufficiently heavy DM particle or a mechanism that changes the available scattering kinematics.

The LZ collaboration has itself examined the candidate within such frameworks, using non-relativistic effective field theory (NREFT) interactions and inelastic DM scattering~\cite{LZ2026Extended}. 
These analyses probe how different interaction structures and kinematics can accommodate a high-energy recoil, but they retain the standard picture in which the incident DM is drawn from the non-relativistic Galactic halo. 
In these scenarios, the event is accommodated by heavy halo DM, with preferred WIMP masses above $\sim200\,\mathrm{GeV}$, for which NREFT operators and inelastic scattering shift the recoil spectrum toward high energies and suppress the low-energy region.

In this work, we instead explore the possibility that the candidate arose from elastic scattering of a light boosted DM (BDM) particle off xenon. 
BDM provides the required incident energy without relying on the extreme high-velocity tail of the Galactic halo distribution~\cite{Agashe:2014yua,Kong2015BDM,Alhazmi2017BDM,Kim2017Collider,Giudice:2017zke,Chatterjee:2018mej,Kim:2018veo,Bringmann:2018cvk,Ema:2018bih,Kim2019DarkStrahlung,Heurtier:2019rkz,DeRoeck:2020ntj,Jho:2020sku,Alhazmi:2020fju,Jho:2021rmn,Guha:2024mjr,Choi:2024ism,Alhazmi:2025nvt,Guha:2025tjf,Alhazmi:2025mdh}. 
A common realization is that a heavier state can annihilate into a lighter state, producing energetic DM particles~\cite{Belanger:2011ww}. 
Specifically, we consider a model containing two Dirac fermions $\chi_2$ and $\chi_1$, with a mass hierarchy $m_2 > m_1$, and focus on the annihilation process
\[\chi_2\bar\chi_2\rightarrow\chi_1\bar\chi_1\,.\]
For non-relativistic $\chi_2$, energy conservation fixes the energy of each daughter to $E_1\simeq m_2$, so the Lorentz factor of the $\chi_1$ particles is $\gamma_1\simeq m_2/m_1$ and is determined by the dark-sector mass spectrum alone. 
The number densities do not change this energy; the size of the boosted flux instead depends on the $\chi_2$ number density, i.e., on its abundance fraction $r_2=1-r_1$, and on the annihilation cross section. 
Here, $r_1\equiv\Omega_1/\Omega_{\rm DM}$ is the light-component fraction, with $\Omega_1$ and $\Omega_{\rm DM}$ denoting the present-day abundances of the light component and total DM, respectively.
For $m_1\ll m_2$, the population of the annihilation product $\chi_1$ is highly relativistic and can transfer substantially more energy to a xenon nucleus than an ordinary halo DM of comparable mass. 
This makes BDM a well-motivated candidate for explaining a high-energy recoil, with a predicted spectrum depending on the specific form of the DM-nucleon interaction, as shown in previous studies~\cite{Alhazmi:2026efz, Kannike:2026qyl, Heikinheimo:2026kwp, Mahapatra:2026glu, Chauhan:2026udz}.\footnote{Given the extensive literature on the LZ high-energy recoil candidate, we cite here the studies most directly relevant to its interpretation in terms of BDM.}

In this work, we examine three Lorentz structures for elastic scattering of the boosted $\chi_1$ state off xenon nuclei: the scalar--pseudoscalar interaction (SP), the axial-vector--vector interaction (AV), and the axial-vector--axial-vector interaction (AA). 
We first identify the parameter space consistent with the relic abundance of DM by using the \texttt{CLASS} code~\cite{DiegoBlas_2011}. 
We then calculate the corresponding differential recoil spectra using relativistic two-body kinematics and compare their ability to accommodate the high-energy LZ candidate while avoiding an excessive contribution at lower recoil energies. 
Within the parameter choices studied, the SP operator provides the most suitable recoil spectrum for the LZ event. 
We therefore use SP as the benchmark interaction in the subsequent cosmological analysis. 
This selection is based on the recoil spectrum behavior in our setup and is not intended to establish a universal preference for SP over other possible interactions.

The same two-component framework also has implications for the formation of cosmic structure. The standard \LCDM{} model successfully describes the large-scale distribution of matter. On the other hand, its predictions on subgalactic scales may be in tension with observations (see Refs.~\cite{Bullock2017SmallScale,Sales:2022ich} for reviews). 
Warm DM (WDM) provides one possible route to reducing small-scale power through free streaming~\cite{Bode:2000gq,Nadler:2026waz}, but conventional thermal-relic explanations generally require particle masses near the keV scale to produce substantial suppression. 
Two-component BDM models offer a different mechanism: a mass hierarchy between dark-sector species can inject kinetic energy into the lighter component, and subsequent self-interactions can redistribute that energy and modify the growth of density perturbations. 
These effects can produce WDM-like features in the matter power spectrum without requiring the DM itself to be a conventional thermal WDM relic~\cite{Kamada:2021muh,Kim:2023onk,Kim:2024ltz}.

Previous studies have investigated the cosmological evolution of two-component BDM through the background energy densities, kinetic-temperature evolution, linear perturbations, matter power spectra, and nonlinear structure formation~\cite{Kamada:2021muh,Kim:2023onk,Kim:2024ltz}. 
These analyses demonstrate that the cosmological impact depends on several parameters, including the mass hierarchy, the relative abundance of the two components, the conversion history, and the strength of dark-sector self-interactions. 
In suitable regions of parameter space, the energy injected into the light component can generate a noticeable suppression of small-scale matter fluctuations and modify the properties of DM halos. 

The redshifted 21-cm signal from neutral hydrogen provides an additional probe of this cosmological evolution. 
During cosmic dawn, the first luminous sources form in DM halos and generate the radiation backgrounds that determine the thermal and ionization history of the intergalactic medium. 
The abundance and clustering of low-mass halos can therefore affect both the evolution and the spatial fluctuations of the 21-cm brightness temperature~\cite{Furlanetto:2006jb, Pritchard2012Review}. 
A suppression of small-scale matter power can alter the formation history of early halos and, in turn, modify the 21-cm power spectrum. 
Forecasts for BDM cosmologies have shown that the sensitivity of this observable depends on the dark-sector parameters and experimental assumptions, including instrumental noise and foreground treatment. 
In some parameter regions, future observations with SKA1-Low~\cite{Mellema:2013,Koopmans:2015sua} may distinguish BDM from the fiducial $\Lambda$CDM prediction~\cite{Lee:2026gqw}.

These considerations motivate the central question of the present study: {\it does the BDM parameter region that provides a suitable explanation of the LZ high-energy recoil also predict an observable departure from $\Lambda$CDM cosmology?} 
To address this question, we first identify the recoil-spectrum behavior of the SP, AV, and AA interactions and select the SP case for further investigation. 
We then focus on a two-component model with $m_1=(10,30,50)\,\mathrm{MeV}$, $m_2=135\,\mathrm{MeV}$, and a mediator mass $m_{\rm med}=(100,200,500)\,\mathrm{MeV}$. 
The mass hierarchy produces a relativistic $\chi_1$ population through $\chi_2\bar \chi_2\rightarrow\chi_1\bar\chi_1$. 
Using the selected benchmark, we calculate the matter power spectrum and the 21-cm power spectrum during cosmic dawn and compare them with their $\Lambda$CDM counterparts, including the projected sensitivity of SKA1-Low. 

Our results highlight how direct detection and 21-cm cosmology probe complementary aspects of this model. 
The xenon recoil spectrum depends on the Lorentz structure of the scattering interaction, while the 21-cm signal is sensitive to how energy transfer between the two DM components affects structure formation. 

The rest of the paper is organized as follows. 
In Sec.~\ref{sec:LZ}, we introduce the two-component BDM framework, discuss the kinematics of the LZ recoil candidate, and compare the xenon recoil spectra for the SP, AV, and AA interactions. 
In Sec.~\ref{sec:cosmology}, we calculate the linear matter power spectrum for the selected SP benchmarks and use these results to predict the 21-cm power spectrum during cosmic dawn and assess whether SKA1-Low could distinguish these predictions from \(\Lambda\)CDM. 
We summarize our findings in Sec.~\ref{sec:conclusion}.

%------------------------------------------------
\section{Boosted dark matter and the LUX-ZEPLIN event}
\label{sec:LZ}
%-----------------------------------------------

\subsection{Two-component framework}

We consider two stable DM states $\chi_1$ and $\chi_2$ with $m_1<m_2$. 
Their present density fractions are written as
\begin{equation}
 r_1 \equiv \frac{\Omega_1}{\Omega_{\rm DM}}\,,
 \qquad
 r_2 \equiv \frac{\Omega_2}{\Omega_{\rm DM}}=1-r_1\,.
\end{equation}
The conversion process
\begin{equation}
 \chi_2\bar\chi_2\rightarrow\chi_1\bar\chi_1
 \label{eq:conversion}
\end{equation}
controls the relative abundance of the two components in the thermal history considered in this work~\cite{Belanger:2011ww}. 
In the Galactic halo, the same process produces a relativistic population of $\chi_1$. 
For the non-relativistic initial $\chi_2$, the energy of each boosted daughter is approximately
\begin{equation}
 E_{\chi_1}\simeq m_2\,.
 \label{eq:boost_energy}
\end{equation}
The boost factor is therefore $\gamma_1\simeq m_2/m_1$ when the mass hierarchy is large.

Measurements of the CMB constrain the energy deposited in the primordial gas by residual DM annihilation into visible final states~\cite{Planck:2018vyg}. 
This motivates us to consider three representative interactions with suppressed annihilation into light Standard-Model (SM) fermion pairs. 
At tree level, the SP and AV interactions give $p$-wave annihilation, while the AA interaction admits an $s$-wave contribution that is helicity suppressed by $m_f^2/m_1^2$~\cite{Kumar2013Matrix}. 
In a two-component scenario, the CMB constraint on $p$-wave annihilation depends on both the abundance and the velocity dispersion of $\chi_1$, which can be heated when self-scattering redistributes the energy injected by $\chi_2\bar{\chi}_2\to\chi_1\bar{\chi}_1$~\cite{Kamada:2021muh}.

The SP, AV, and AA interactions correspond to the $F_3$, $F_6$, and $F_8$ operators, respectively~\cite{Kumar2013Matrix}. 
A schematic mediator realization can be written as
\begin{equation}
\mathcal{L}_{\rm int}^{\rm SP}
\supset
g_\chi a \bar\chi_1 \chi_1
+i a\sum_{f} g_f \bar f\gamma^5 f\,,
 \label{eq:F3lag}   
\end{equation}
\begin{equation}
 \mathcal{L}_{\rm int}^{\rm AV}
 \supset
 g_\chi A_\mu\bar\chi_1\gamma^\mu\gamma^5\chi_1
 +\sum_{f}g_f A_\mu\bar f\gamma^\mu f\,,
 \label{eq:F6lag}
\end{equation}
\begin{equation}
 \mathcal{L}_{\rm int}^{\rm AA}
 \supset
 g_\chi V_\mu\bar\chi_1\gamma^\mu\gamma^5\chi_1
 +\sum_{f}g_f V_\mu\bar f\gamma^\mu \gamma^5 f\,,
 \label{eq:F8lag}
\end{equation}
where $a$, $A_\mu$, and $V_\mu$ denote the mediators and $f$ denote the relevant SM fermion fields. 
The full mediator propagator and the velocity and momentum dependence of the matrix element are retained when evaluating the LZ recoil spectrum.

\subsection{Kinematic scale selected by the recoil energy}

For elastic scattering of a boosted $\chi_1$ on a xenon nucleus of mass $m_N$, the maximum recoil energy is
\begin{equation}
 E_R^{\rm max}
 =
 \frac{2m_N\left(E_{\chi_1}^2-m_1^2\right)}
 {m_N^2+m_1^2+2m_NE_{\chi_1}}\,.
 \label{eq:ERmax}
\end{equation}
Using Eq.~\eqref{eq:boost_energy}, the limit of $m_1\ll m_2\ll m_N$ gives
\begin{equation}
 E_R^{\rm max}\simeq \frac{2m_2^2}{m_N}\,.
 \label{eq:ERapprox}
\end{equation}
A recoil near $248\,\mathrm{keV}$ therefore requires
\begin{equation}
 m_2\gtrsim123\,\mathrm{MeV}
 \label{eq:m2threshold}
\end{equation}
for the xenon nucleus target.

\subsection{The LZ event and recoil spectrum}

In this section, we assess the compatibility of the three operators we introduced earlier with the observed LZ event. 
The main difficulty in interpreting such a high-energy recoil with DM scattering is that producing a recoil at large $E_R$ generally requires a sufficiently energetic incoming particle, while the same scattering process can also populate a much larger number of events at lower recoil energies. 
A BDM population, with an incoming momentum $p$ larger than that expected for particles in the Galactic halo, can alleviate this kinematic limitation by providing enough energy to produce a recoil as large as $248~\mathrm{keV}$. 
In this sense, boosting allows the kinematically accessible recoil range to extend to higher energies and makes the observed event possible without requiring an exceptionally large DM mass. 
However, a sufficiently large incoming momentum does not by itself guarantee that the resulting recoil spectrum is concentrated near the observed energy. 
As the recoil energy increases, the corresponding momentum transfer $q$ also becomes large, and the scattering amplitude can acquire a significant $q$-dependence through the mediator propagator, particle-level matrix element, and nuclear response. 
In particular, coherent nuclear scattering can be strongly suppressed at large momentum transfer by the nuclear form factor. 
Consequently, even when the BDM has enough momentum to produce a $248~\mathrm{keV}$ recoil, the scattering rate at this energy may remain small compared with the rate at lower recoil energies. 
The relevant question is therefore not only whether the $248~\mathrm{keV}$ recoil is kinematically accessible, but also whether the interaction structure produces a recoil spectrum with sufficiently little low-energy activity to be compatible with the isolated high-energy event. 

The expected number of events in LZ is 
\begin{equation}
N = \Phi N_T T \sum_{N} f_N \int dE_R \epsilon(E_R) \frac{d\sigma_N}{dE_R}\,,    
\label{eq:num_events}
\end{equation}
where $\Phi$ is the BDM flux, $f_N$ is the isotope abundance, $N_T T$ is the exposure, and $\epsilon(E_R)$ is the LZ nuclear recoil detection efficiency~\cite{LZ2026Extended}, which is 96\% in the range 14-250 keV but falls below 50\% for $E_R\gtrsim 270\,\rm{keV}$. 
The differential cross section for scattering between $\chi_1$ and nucleus N, with a mass of $m_N$, is given by
\begin{equation}
 \frac{d\sigma_N}{dE_R} = \frac{\overline{|M|^2}}{32 \pi m_N p^2}\,,   
\end{equation}
where $\overline{|M|^2}$ is the spin-averaged squared amplitude. 
We consider the three Lorentz structures introduced above and characterize their predicted recoil spectra using
\begin{equation*}
 R_{100} \equiv \frac{N(E_R < 100~ \rm keV)}{N (E_R > 200 ~\rm keV)}  
\end{equation*}
which quantifies the relative contribution of low-energy recoils to the events predicted in the high-energy region~\cite{Kannike:2026qyl}. 
The numerator is the expected number of observed recoils below \(100\,\mathrm{keV}\), while the denominator is the expected number above \(200\,\mathrm{keV}\) within the energy domain considered in the calculation. 
A smaller value of \(R_{100}\) indicates a smaller low-energy contribution relative to the high-energy population. 
This diagnostic is particularly relevant for the LZ candidate because a viable interpretation should account for the high-energy recoil without producing an excessive population of lower-energy events~\cite{Kannike:2026qyl}. 

The momentum transfer dependence may be schematically encoded in nuclear response functions. 
Their form depends on the Lorentz and isospin structure of the underlying interaction. 
For coherent interactions, such as a vector mediator coupled to the nuclear charge, we have 
\begin{equation}
\overline{|{\cal M}_{\rm AV}|^2}\propto  Z^2F^2_H (Q^2)\,,    
\end{equation}
where $Z$ is the atomic number of xenon and $F_H$ is the Helm form factor~\cite{PhysRev.104.1466, LEWIN199687} with $Q^2\equiv -q^2 = 2 m_N E_R$. 
The Helm form factor describes the loss of coherence at large momentum transfer. 
This suppression reduces the high-energy contribution even when the incident BDM particle has sufficient energy to reach the observed recoil. 

For the pseudoscalar mediator, the Helm factor cannot describe the nuclear response. 
The corresponding nuclear response is spin-dependent and momentum-dependent. 
Therefore, the corresponding recoil spectrum can be obtained schematically by defining the spin-averaged squared nuclear-scattering amplitude as 
\begin{equation}
    \overline{|{\cal M}_{\rm SP}|^2}\propto \frac{\mathcal{K_\chi}(Q^2)}{(m_a^2+Q^2)^2}\sum_{\tau,\tau'=0,1} c_\tau(Q^2)c_{\tau'}(Q^2)W_{\Sigma''}^{\tau \tau'}(Q)\,,   
    \label{eq:amp_SP}
\end{equation}
where $W^{\tau\tau'}_{\Sigma''}$ and $c_{\tau}$ denote the isotope-dependent spin-longitudinal nuclear response and the isoscalar/isovector nucleon coupling, respectively~\cite{Fitzpatrick:2012ix, Anand:2013yka}. 
The factor $\mathcal{K}_{\chi}(Q^2)$ is given by $Q^2(4m_1^2+Q^2)$, the momentum-dependent kinematic factor in the spin-averaged squared amplitude. 

The AA interaction also probes nuclear spin, but its leading spatial axial current receives both spin-longitudinal and spin-transverse contributions. 
The corresponding spectrum depends on the $\Sigma''$ and $\Sigma'$ responses weighted by the longitudinal and transverse projections of the relativistic DM axial tensor. 
Unlike the SP interaction, the leading axial nucleon current does not require an explicit momentum factor at each nuclear vertex. 
The AA spectrum can therefore retain a substantial low-energy contribution, despite avoiding the coherent charge suppression of the AV case. 
The comparison of SP and AA is consequently controlled by both their particle-level kinematic factors and their different combinations of nuclear-spin responses. 

\begin{figure}[!t]
    \centering
    \includegraphics[width=1\linewidth]{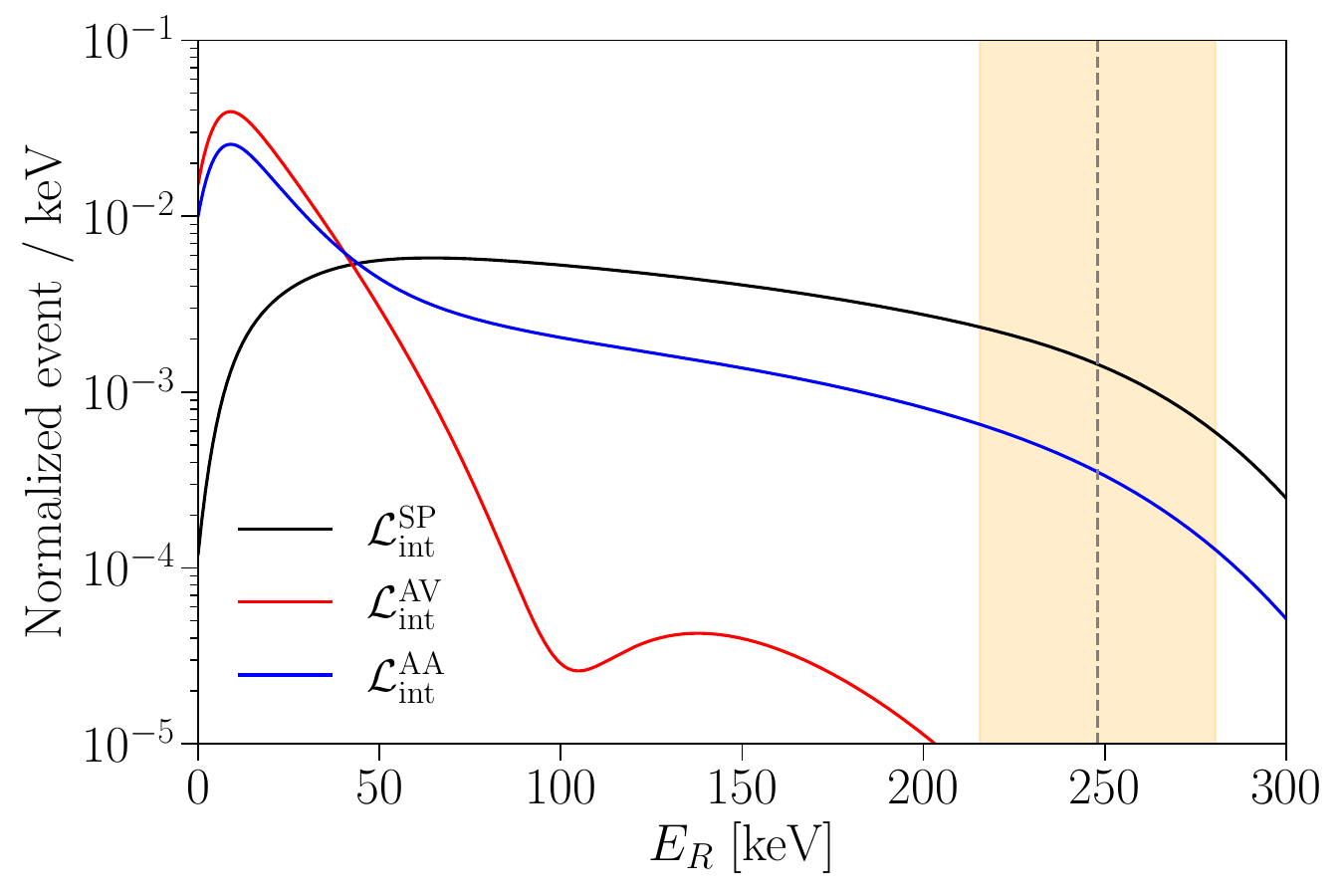}
    \caption{Predicted recoil-energy spectra, $dN/dE_R$, in the LZ experiment for the interaction Lagrangians $\cal{L}_{\rm int}^{\rm SP}$(black), $\cal{L}_{\rm int}^{\rm AV}$(red), and $\cal{L}_{\rm int}^{\rm AA}$(blue). 
    The spectra are evaluated at $m_1=10\,{\rm MeV}, m_2=135\,{\rm MeV}, m_a=m_A=m_V=200\,{\rm MeV}$, and each is normalized to one expected event over $0 \le E_R \le 300\,{\rm keV}$. 
    The gray dashed line and orange shaded region indicate the LZ event $1\sigma$ interval, $248\pm32.5\,{\rm keV}$. 
    In each case, the characteristic parameter $R_{100}$ takes values 3.2, 4153.3, and 22.5 for the SP, AV, and AA interactions, respectively.}
    \label{fig:normalized_event_operator}
\end{figure}

Fig.~\ref{fig:normalized_event_operator} compares the normalized recoil-energy spectra predicted by the three interaction Lagrangians, $\cal{L}_{\rm int}^{\rm SP}$, $\cal{L}_{\rm int}^{\rm AV}$, $\cal{L}_{\rm int}^{\rm AA}$, with each spectrum normalized to one expected event over $0\le E_R\le 300\,{\rm keV}$. The characteristic parameter $R_{100}$ takes the values 3.2, 4153.3, and 22.5 for the SP, AV, and AA interactions, respectively. Interpreting the LZ event at $E_R\simeq 248$ keV requires a signal that can account for this high-energy recoil while remaining compatible with the data at lower recoil energies. Although all three interactions predict more low-energy than high-energy events, the SP interaction yields the smallest $R_{100}$ for this benchmark. This motivates our focus on the SP interaction in the following analysis.
The relatively small $R_{100}$ obtained for the SP interaction reflects the momentum dependence of its squared amplitude. The factor $Q^2(4m_1^2+Q^2)$ in Eq.~\eqref{eq:amp_SP} suppresses scattering at small momentum transfer and reduces the relative contribution of low-energy recoils. Since $R_{100}$ characterizes the shape of the recoil spectrum rather than its overall normalization, we next examine how the SP spectrum changes with $m_1$ and $m_a$. These parameters directly enter the momentum-dependent part of the scattering amplitude and therefore modify the relative contributions of low- and high-energy recoils.

\begin{figure}[!t]
    \centering
    \includegraphics[width=1\linewidth]{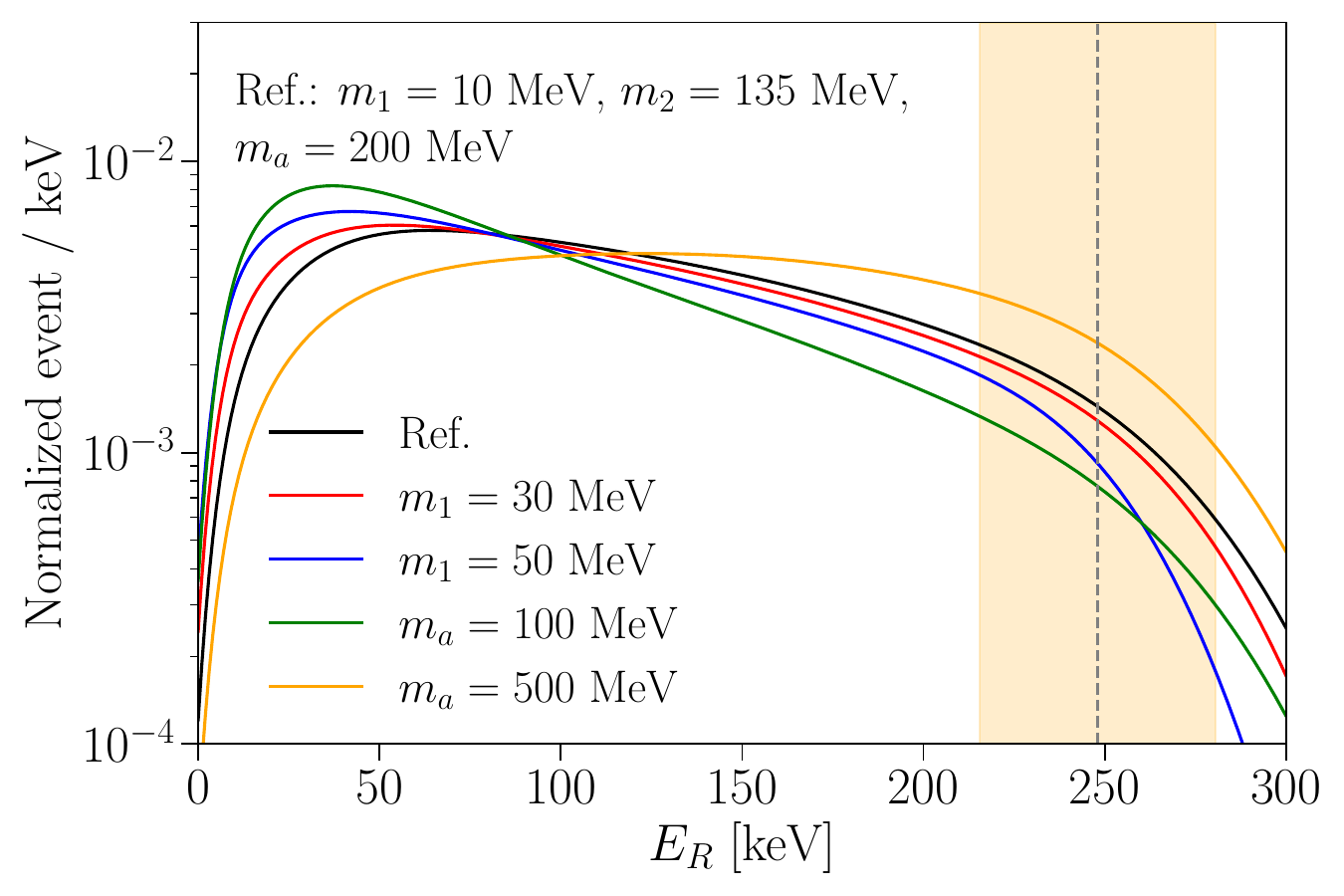}
    \caption{Normalized recoil-energy spectra for the SP interaction $\cal{L}_{\rm int}^{\rm SP}$, illustrating their dependence on the light dark matter mass $m_1$ and the mediator mass $m_a$. The black curve corresponds to the reference point $m_1=10\,{\rm MeV}$, $ m_2=135\,{\rm MeV}$, and $m_a=200\,{\rm MeV}$. The smaller $m_1$ and the larger $m_a$ increase the relative contribution of high-energy recoils, yielding a recoil spectrum more favorable for accommodating the LZ event.} 
    \label{fig:normalized_event_vary_m}
\end{figure}

Fig.\,\ref{fig:normalized_event_vary_m} shows the normalized recoil-energy spectra by varying $m_1$ and $m_a$ for the SP interaction. The dependence on $m_1$ and $m_a$ can be understood from the momentum dependence of the spin-averaged squared amplitude for the SP interaction.
We consider the isoscalar condition in this study. Decreasing $m_1$ enhances the relative importance of the $Q^4$ term compared to the $4 m_1^2 Q^2$ term in the numerator, thus reducing the relative weight of low-energy recoils. 
Increasing $m_a$ weakens the momentum dependence of the propagator factor, $(m_a^2+Q^2)^{-2}$, reducing its relative suppression of high-energy recoils. Consequently, both a smaller $m_1$ and a larger $m_a$ shift the normalized spectrum toward higher recoil energies, yielding a spectral shape more favorable for accommodating the high-energy LZ event.

%---------------------------------------
\section{Cosmological evolution of the LUX-ZEPLIN motivated region}
\label{sec:cosmology}
%-----------------------------------------
\subsection{Matter perturbations}
\label{subsec:matter}

The cosmological evolution follows the two-component BDM framework developed in Refs.~\cite{Kim:2023onk,Kim:2024ltz}. The conversion process in Eq.~\eqref{eq:conversion} transfers energy from the heavy component to the light component and generates a nonthermal velocity dispersion for $\chi_1$. The effect can suppress the growth of perturbations below a characteristic scale and produce a WDM-like matter power spectrum even when both components originate as cold DM.
The strength of this effect depends on the DM masses, the abundance fraction, and the DM self-interaction. The LZ recoil kinematics require a sufficiently heavy $\chi_2$, while a lighter $\chi_1$ yields a smaller $R_{100}$ for the SP benchmark. A smaller $r_1$ can enhance the BDM flux entering Eq.~\eqref{eq:num_events}. We also vary the mediator mass $m_a$ to assess its impact on the small-scale suppression.

We solve the background and linear perturbation equations for each LZ-motivated benchmark.
The primary observable is the total matter power spectrum $P_m(k,z)$ defined as
\begin{equation}
    \left\langle
    \delta_m(\bm{k},z)\delta^{*}_m(\bm{k}',z)
    \right\rangle
    =(2\pi)^3\delta_{\rm D}^{(3)}(\bm{k}-\bm{k'})P_m(k,z)
\end{equation}
where $\delta_m(\bm{k},z)$ is the Fourier transform of the total matter density contrast $\delta_m(\mathbf x,z)\equiv(\rho_m(\mathbf x,z)-\bar{\rho}_m(z))/\bar{\rho}_m(z)$, with $\rho_m$ and $\bar{\rho}_m$ representing the total matter density and its homogeneous background value, respectively, and $\delta^{(3)}_{\rm D}$ is the three-dimensional Dirac delta function.

\begin{figure}[t]
\centering
\includegraphics[width=1\linewidth]{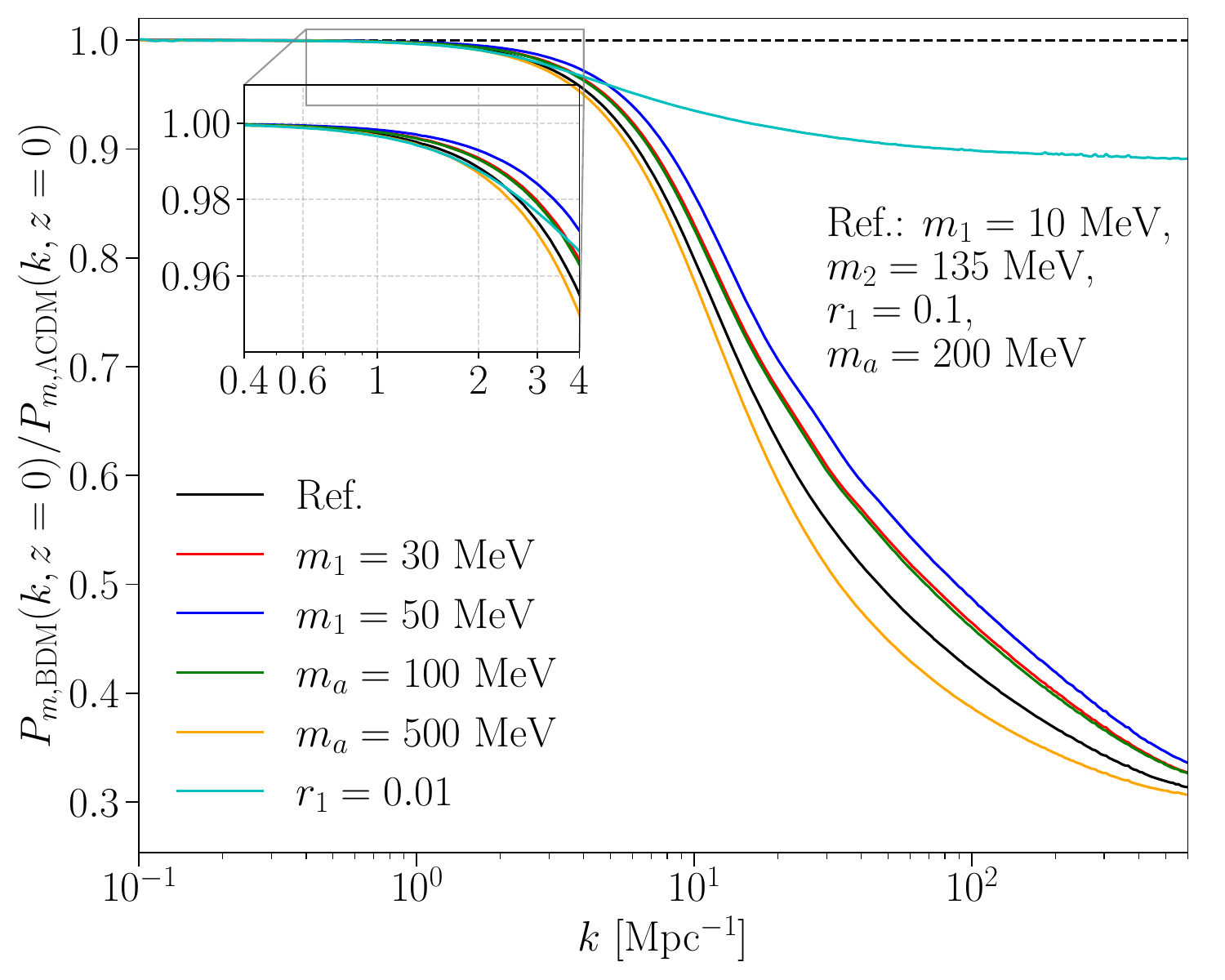}
\caption{
Ratio of the linear matter power spectrum in the BDM model with the scalar-pseudoscalar (SP) interaction to the \LCDM{} prediction at $z=0$. The black curve denotes the reference benchmark with $m_1=10\,{\rm MeV},m_2=135\,{\rm MeV},r_1=0.1,m_a=200\,{\rm MeV}$. The colored curves show the dependence on $m_1, m_a, r_1$, with the other benchmark masses and abundance fractions held fixed. Increasing $m_1$ weakens the small-scale suppression, whereas increasing $m_a$ enhances it through the corresponding increase in the $\chi_1$ self-interaction strength. A smaller light-component fraction $r_1$ also reduces the suppression of the total matter power spectrum. }
\label{fig:Pm}
\end{figure}

Fig.~\ref{fig:Pm} shows the ratio of the matter power spectrum at $z=0$ for the LZ-motivated benchmark points. The black curve corresponds to the reference point with $m_1=10\,{\rm MeV}$, $m_2=135\,{\rm MeV}$, $r_1=0.1$, and $m_a=200\,{\rm MeV}$. At large scales, $k\lesssim 1\,{\rm Mpc}^{-1}$, all of the models remain close to the \LCDM{} prediction. The differences become apparent at larger wavenumbers, where the self-heating of the light component suppresses the growth of matter perturbations.

Increasing $m_1$ weakens the suppression of the small-scale matter power spectrum. When $m_1$ increases by a larger fraction than $T_1$, the kinetic temperature of $\chi_1$, the ratio $T_1/m_1$ falls and the typical thermal speed of $\chi_1$ decreases. The resulting weaker pressure support against gravity allows small-scale density perturbations to grow more easily.

The dependence on the mediator mass shows the opposite trend, which can be understood from the relic-abundance requirement. To maintain a fixed $r_1$, sufficiently efficient $\chi_1\bar{\chi}_1\to f\bar f$ annihilation is required. 
For a fixed non-relativistic velocity distribution, the thermally averaged annihilation cross section approximately scales as
\begin{equation}
    \langle \sigma v\rangle_{11\to f\bar f} \propto \frac{g_\chi^2 g_f^2 m_1^2}{(m_a^2-4m_1^2)^2}.
    \label{eq:cross_section_ann}
\end{equation}
For fixed $g_f$, increasing $m_a$ suppresses the annihilation cross section away from the resonance, requiring a larger $g_{\chi}$ to maintain the desired relic abundance. In the heavy-mediator limit, the self-interaction cross section of $\chi_1$ approximately scales as
\begin{equation}
    \frac{\sigma_{\rm self1}}{m_1}\propto\frac{g_\chi^4 m_1}{m_a^4}.
    \label{eq:cross_section_self}
\end{equation}
The increase in $g_\chi$ required by the relic-abundance condition can therefore compensate for the suppression associated with a heavier mediator and enhance the self-interaction. However, sufficiently large couplings may eventually challenge the perturbative validity of the model.

Decreasing $r_1$ also weakens the suppression of the matter power spectrum. Although self-heating can become more efficient per $\chi_1$ particle at smaller $r_1$, the reduced abundance of $\chi_1$ limits its contribution to the total matter density perturbation. 

\subsection{The 21-cm signal during cosmic dawn}
\label{subsec:21cm}

The redshifted 21-cm line of neutral hydrogen provides a direct probe of the high-redshift intergalactic medium and the formation of the first luminous sources \cite{Furlanetto:2006jb,Pritchard2012Review}. This epoch is especially useful for the present study because the density field retains a closer connection to the linear matter perturbations than low-redshift nonlinear structure. 

We compute the 21-cm signal using the semi-numerical code, \texttt{21cmFirstCLASS}~\cite{Flitter_2024}, with the matter power spectra obtained in Sec.~\ref{subsec:matter} as the cosmological input. The altered abundance and formation history of low-mass halos modify the onset of the Ly$\alpha$ background, X-ray heating, and reionization. 
For a detailed discussion of how BDM cosmology affects these processes, see Ref.~\cite{Lee:2026gqw}.
We adopt the fiducial astrophysical parameter values of EOS2021~\cite{Munoz:2021psm} for both BDM and \LCDM{}, keeping them fixed unless otherwise specified. 

We define the spatial fluctuations of the 21-cm brightness temperature as
\begin{equation}
    \Delta T_{21}(\bm{r},z)=\delta T_{b}(\bm{r},z)-\overline{\delta T}_{b}(z)
    \label{eq:21cm_fluctuation}
\end{equation}
where $\delta T_{b}(\bm r,z)$ is the observed differential brightness temperature relative to the CMB, and $\overline{\delta T}_{b}$ denotes its spatial average.
The 21-cm power spectrum $P_{21}(k,z)$ is defined through
\begin{equation}
    \left\langle\Delta T_{21}(\bm k,z) \Delta T_{21}^{*}(\bm k',z) \right\rangle = (2\pi)^3 \delta_{\rm D}^{(3)}(\bm k-\bm k')P_{21}(k,z)
    \label{eq:def_21cm_power}
\end{equation}
where $\Delta T_{21}(\bm k,z)$ is the Fourier transform of $\Delta T_{21}(\bm r,z)$. 
We then calculate the dimensionless 21-cm power spectrum
\begin{equation}
 \Delta_{21}^2(k,z)
 =\frac{k^3}{2\pi^2}P_{21}(k,z)
 \label{eq:P21}
\end{equation}
for the LZ-motivated benchmark points and compare it with the \LCDM{} prediction.

\begin{figure}[!t]
    \centering
    \includegraphics[width=\linewidth]{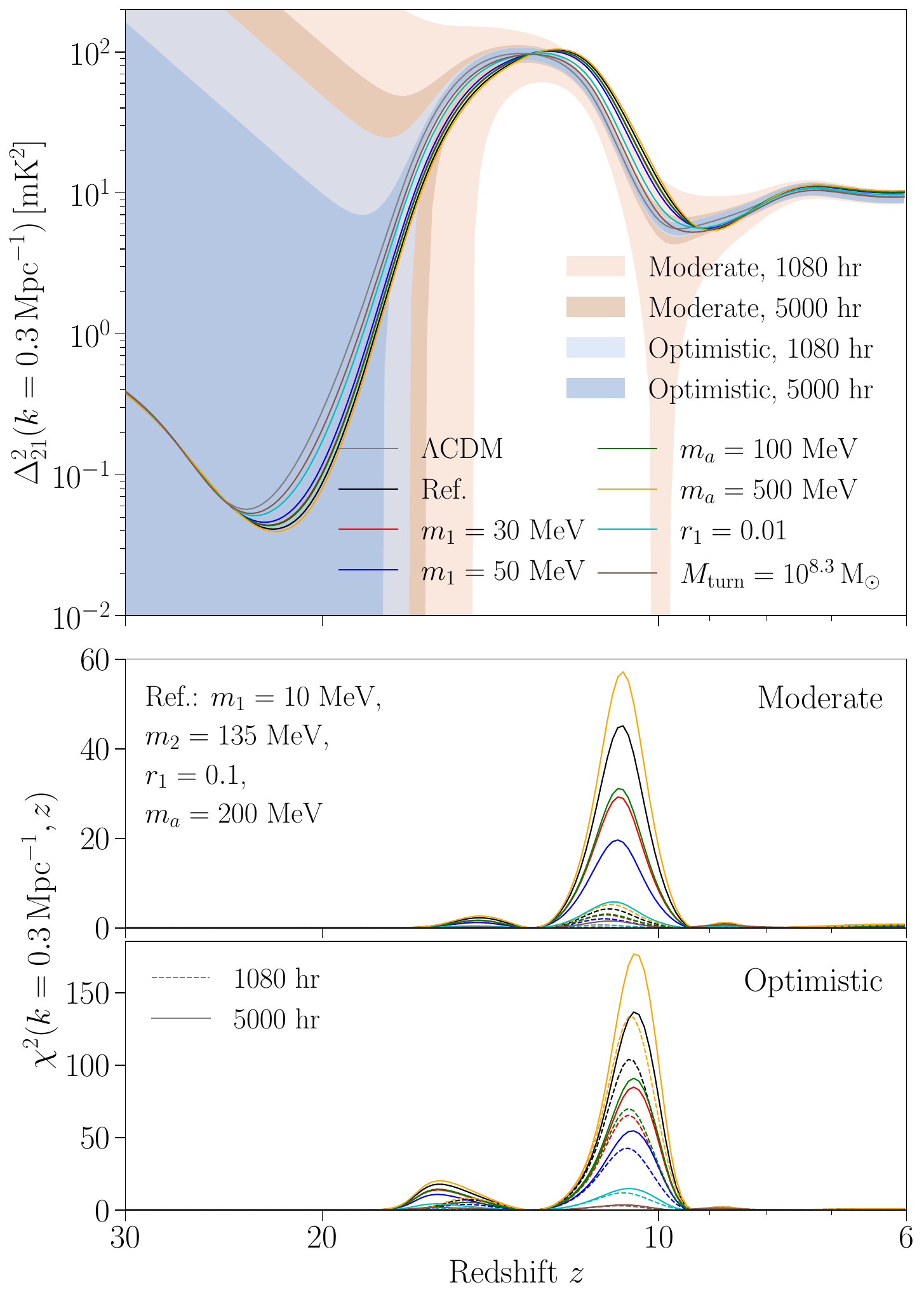}
    \caption{Redshift evolution of the 21-cm power spectrum, $\Delta_{21}^2(k,z)$, at $k=0.3\,{\rm Mpc}^{-1}$ (upper panel), and the corresponding $\chi^2(k,z)$ relative to $\Lambda$CDM for the moderate (middle panel) and optimistic (lower panel) SKA1-Low observational scenarios. The gray curve in the upper panel denotes $\Lambda$CDM, while the black curve corresponds to the reference BDM benchmark with $m_1=10\,{\rm MeV}$, $m_2=135\,{\rm MeV}$, $r_1=0.1$, and $m_a=200\,{\rm MeV}$. The colored curves show the effects of varying the BDM parameters $m_1$, $m_a$, and $r_1$ individually. The brown curve represents the reference BDM benchmark with $M_{\rm turn}$ set to $10^{8.3}\,\rm M_\odot$ and all other parameters held fixed.
    In the upper panel, the orange and blue shaded regions represent the projected SKA1-Low uncertainties under the moderate and optimistic scenarios, respectively, with lighter and darker shades corresponding to observing times of 1080 and 5000 hours. In the middle and lower panels, dashed and solid curves correspond to observing times of 1080 and 5000 hours, respectively.}
    \label{fig:Delta21}
\end{figure}

To assess the observability of the difference between LZ-motivated BDM and \LCDM{}, we forecast the SKA1-Low sensitivity using the standard power spectrum sensitivity framework implemented in \texttt{21cmSense} \cite{Pober:2013jna}, adopting the moderate and optimistic foreground scenarios described in the appendix of Ref.~\cite{Lee:2026gqw}. We denote by $\sigma_{\rm SKA}(k,z)$ the projected $1\sigma$ uncertainty in the 21-cm power spectrum $\Delta^2_{21}(k,z)$, including both thermal noise and sample variance. The \LCDM{} 21-cm power spectrum is used as the fiducial signal for calculating the sample-variance contribution. This uncertainty is evaluated separately for each observational scenario at observing times of 1080 and 5000 hr. We additionally consider a 10\% theoretical uncertainty relative to the \LCDM{} 21-cm power spectrum, defined as
\begin{equation}
    \sigma_{\rm theo}(k,z)=0.1\,\Delta^2_{21,\Lambda \rm CDM}(k,z).
    \label{eq:theo_err}
\end{equation}
The total uncertainty is given by
\begin{equation}
    \sigma_{\rm tot}^2(k,z)=\sigma^2_{\rm SKA}(k,z)+\sigma^2_{\rm theo}(k,z).
    \label{eq:tot_err}
\end{equation}

The upper panel of Fig.~\ref{fig:Delta21} shows the redshift evolution of the 21-cm power spectrum at $k=0.3\,{\rm Mpc}^{-1}$ for the LZ-motivated BDM benchmarks and \LCDM{}. In \LCDM{}, the earlier formation of low-mass halos leads to an earlier buildup of the Ly$\alpha$ and X-ray backgrounds, causing the 21-cm power spectrum to increase at higher redshifts. In contrast, the suppression of small-scale matter perturbations in BDM delays the formation of early luminous sources, shifting the evolution of the 21-cm signal toward lower redshifts. All benchmarks exhibit a similar overall evolution, with a prominent peak around $z\simeq12$--$13$, while differences in their timing become apparent during the rapid evolution of the signal. As a result, the BDM and \LCDM{} power spectra cross at different redshifts, leading to changes in their relative amplitudes throughout cosmic dawn and reionization.

We use the fiducial \LCDM{} 21-cm power spectrum as mock data and quantify the difference between the BDM and \LCDM{} predictions relative to the total uncertainty through
\begin{equation}
    \chi^2(k,z)\equiv \left(\frac{\Delta^2_{21,\rm BDM}(k,z)-\Delta^2_{21,\Lambda\rm CDM}(k,z)}{\sigma_{\rm tot}(k,z)}\right)^2.
    \label{eq:chi2}
\end{equation}
To isolate the effects of BDM, we adopt the same astrophysical parameters for all benchmark points unless otherwise specified.

The middle and bottom panels of Fig.~\ref{fig:Delta21} show the $\chi^2(k,z)$ at $k=0.3\,{\rm Mpc}^{-1}$ under the moderate and optimistic observational scenarios, respectively. The dashed and solid color lines correspond to observing times of 1080 and 5000 hours.
At this wave number, the largest value of $\chi^2$ is near $z\simeq11$. As shown in the upper panel, the power declines at lower redshifts in BDM compared to \LCDM{}, producing a pronounced difference between the spectra relative to the projected uncertainty. 
Considering all usable $(k,z)$ bins gives $\chi^2_{\rm tot}\equiv\sum_{k,z}\chi^2(k,z)\simeq40.8$ for the reference benchmark in the moderate scenario with 1080 hours of observation.
Under the same observing conditions, the $m_a=500\,\mathrm{MeV}$ benchmark with a lower $R_{100}$ yields a higher $\chi^2_{\rm tot}\simeq49.6$ than the reference benchmark.
Extending the observing time to 5000 hours or adopting the optimistic scenario reduces the projected uncertainty and increases $\chi^2(k,z)$. A smaller feature in $\chi^2(k,z)$ also emerges near $z\simeq16$ during the earlier rise of the power spectrum and is most apparent in the optimistic scenario with 5000 hours of observation.

However, the LZ interpretation favors smaller $r_1$, because a larger abundance of the heavier component produces a more boosted $\chi_1$ flux. 
For the $r_1=0.01$ benchmark (cyan line), the suppression of small-scale structure is weaker, as shown in Fig.~\ref{fig:Pm}. 
In addition, the 21-cm power spectrum is closer to \LCDM{}, and $\chi^2_{\rm tot}$ is decreased to 6.17.

Moreover, astrophysical parameters can affect the evolution of the 21-cm signal by altering the properties of early luminous sources~\cite{Greig_2017,Park_2019}. As an example, we consider $M_{\rm turn}$, which characterizes the halo mass scale below which star formation is suppressed. 
Decreasing $M_{\rm turn}$ accelerates the buildup of luminous sources and can partially offset the BDM-induced delay in the evolution of the 21-cm power spectrum. 
The brown curves in Fig.~\ref{fig:Delta21} show the results obtained by 
lowering $M_{\mathrm{turn}}$ from $10^{8.7}\,{\rm M_\odot}$ to $10^{8.3}\,{\rm M_\odot}$ in the reference BDM benchmark. 
As shown in the upper panel, lowering $M_{\rm turn}$ in the reference BDM model offsets much of the BDM-induced delay, bringing the redshift evolution of the 21-cm power spectrum closer to the fiducial \LCDM{} prediction. 
In the moderate scenario with 1080 hours of observation, this change reduces $\chi^2_{\rm tot}$ to 2.00. 
The preference for smaller $r_1$ in the LZ interpretation and the ability of astrophysical variations to partially offset BDM-induced changes in the 21-cm power spectrum can make it more difficult to distinguish the LZ-motivated BDM scenario from \LCDM{} using 21-cm observations.

%---------------------------------------
\section{Conclusions}
\label{sec:conclusion}
%---------------------------------------

In this work, we studied the cosmological implications of interpreting the $248\,\mathrm{keV}$ LZ nuclear recoil candidate within a two-component BDM model. 
Our previous studies showed that energy transfer between the two components can suppress small-scale structure and produce a 21-cm signal distinguishable from that of $\Lambda$CDM in parts of the BDM parameter space. Here, we examined whether these signatures persist in the parameter space motivated by the LZ recoil.

We compared the normalized xenon recoil spectra for the SP, AV, and AA interactions. At the reference benchmark, the SP interaction gives the smallest ratio $R_{100}$ of the number of recoils below $100\,\mathrm{keV}$ to the number of recoils above $200\,\mathrm{keV}$. We therefore focused on the SP interaction for the cosmological analysis. For this interaction, a smaller light-component mass $m_1$ or a larger mediator mass $m_a$ increases the relative contribution of high-energy recoils over the mass range considered.

For the SP benchmarks, self-heating of the light component suppresses the linear matter power spectrum on small scales at $z=0$. The suppression is stronger for smaller $m_1$ or larger $m_a$, the same mass choices that increase the relative contribution of high-energy xenon recoils. Reducing $r_1$ has two competing effects. A smaller $r_1$ leaves more $\chi_2$ particles available to annihilate, increasing the flux of boosted $\chi_1$ particles reaching LZ. At the same time, $\chi_1$ accounts for less of the total DM, so its self-heating produces a weaker suppression of small-scale power.

The suppression of small-scale power delays the formation of first galaxies, shifting features in the cosmic dawn 21-cm power spectrum to lower redshifts. For $1080$ hours of SKA1-Low observations under the moderate foreground scenario, the reference benchmark ($r_1=0.1$, $m_a=200\,\mathrm{MeV}$) gives $\chi^2_{\rm tot}\simeq40.8$ relative to \LCDM. Starting from this benchmark, increasing $m_a$ to $500\,\mathrm{MeV}$ raises $\chi^2_{\rm tot}$ to 49.6, whereas reducing $r_1$ to 0.01 lowers it to 6.17. SKA1-Low may therefore distinguish the predicted 21-cm power spectrum from that of \LCDM{} in part of the LZ-motivated parameter space, although the distinction becomes more difficult at the smaller $r_1$ values.

To our knowledge, this is the first study to assess a BDM interpretation of the LZ recoil and its cosmological implications within the same framework. We found the SP interaction as giving the most favorable xenon recoil spectrum among the three interactions studied and used it to predict structure formation and the cosmic-dawn 21-cm power spectrum across the LZ-motivated parameter space. Assuming that the true cosmology is \LCDM{}, our forecasts indicate that SKA1-Low could distinguish the BDM prediction from the \LCDM{} 21-cm power spectrum in only a limited region of that parameter space.

%---------------------------------
\section*{Acknowledgments}
%--------------------------------

RR, ML and JHK are supported in part by the National Research Foundation of Korea (NRF) Grant No. RS-2026-25484206, the BK-21 FOUR program through NRF, and the Institute of Information \& Communications Technology Planning \& Evaluation (IITP)-Information Technology Research Center (ITRC) Grant No. IITP-2025-RS-2024-00437284. 
JCP is supported by the NRF grant funded by the Ministry of Science and ICT (RS-2024-00356960) and by the Global - Learning \& Academic research institution for Master's/PhD students and Postdocs (G-LAMP) Program of the NRF grant funded by the Ministry of Education (RS-2025-25442707). 
KK is supported in part by the National Science Foundation through Grant PHY-2609759. 
We thank APCTP, Pohang, Korea, for its hospitality during the TRP program APCTP-2026-T02.

\bibliography{references.bib}

\end{document}